\documentclass[final,3p,times,twocolumn]{elsarticle}

\usepackage{graphicx}
\usepackage{amssymb}
\usepackage{amsmath}
\usepackage{txfonts}
\usepackage{etoolbox}
\usepackage[colorlinks=true,linkcolor=blue,citecolor=blue,urlcolor=blue]{hyperref}

\journal{Journal of Subatomic Particles and Cosmology}

\begin{document}

\begin{frontmatter}

\title{Hadron--Quark Transition from Neutron-Star Observations and Prospects for Kilohertz Gravitational Waves}

\author[pmo,riken]{Yong-Jia Huang}
\ead{huangyj@pmo.ac.cn}

\address[pmo]{Key Laboratory of Dark Matter and Space Astronomy, Purple Mountain Observatory, Chinese Academy of Sciences, Nanjing 210023, China}
\address[riken]{RIKEN Center for Interdisciplinary Theoretical and Mathematical Sciences (iTHEMS), RIKEN, Wako 351-0198, Japan}

\begin{abstract}
Understanding the QCD phase structure at low temperature and high baryon density is an open problem in modern physics. In this paper, we synthesize recent progress on this problem through data-driven equation-of-state inference and numerical-relativity simulations of binary neutron star mergers. By formulating non-parametric inference as a variational problem, constructing the statistical equation of state continuously from the nuclear crust to the perturbative QCD regime is straightforward. Supporting $\sim 2\,M_\odot$ neutron stars while reaching the asymptotically soft quark limit requires a sound-speed peak followed by extended softening, naturally producing a generalized quark--hadron crossover. Multi-messenger observations strongly favor this crossover over two-phase Maxwell matching in microscopic parity-doublet and NJL models (with a log Bayes factor $\Delta\ln\mathcal{Z} \equiv \ln\mathcal{Z}_{\mathrm{crossover}} - \ln\mathcal{Z}_{\mathrm{Maxwell}} = +7.20 \pm 0.28$)), yielding physically reasonable parameters, with a large chiral-invariant nucleon mass ($M_0 \sim 830\,\mathrm{MeV}$) and a moderate pairing gap ($\Delta_{\mathrm{CFL}} \sim 90\,\mathrm{MeV}$). Although the maximum mass of a non-rotating neutron star strongly affects the stiffness of matter near and beyond the neutron-star core density, it cannot be directly measured by observations. Instead, its dynamical effects appear in binary neutron star mergers. Post-merger kilohertz gravitational waves can resolve degeneracies in the core, suggesting that rapid stiffening from the crossover lowers the dominant peak frequency $f_2$, in contrast to the softening from strong first-order transitions.
\end{abstract}


\end{frontmatter}

\section{Introduction}
\label{sec:intro}

Neutron stars (NSs) provide unique astrophysical laboratories for exploring cold dense matter at supranuclear densities. While chiral effective field theory ($\chi$EFT) rigorously describes nuclear matter up to near nuclear saturation ($n_{\mathrm{sat}} \approx 0.16\,\mathrm{fm}^{-3}$)~\cite{Drischler:2020hwi} and perturbative Quantum Chromodynamics (pQCD) governs the ultra-high density limit (with chemical potential $\mu_B \gtrsim 2.6\,\mathrm{GeV}$)~\cite{Kurkela:2009gj,Gorda:2022jvk}, the intermediate domain remains theoretically uncertain. In recent years, multi-messenger observations have established stringent empirical boundaries on the macroscopic equation of state (EOS). Radio pulsar timing has firmly identified massive NSs near $2\,M_\odot$, notably PSR~J0740+6620 ($2.08 \pm 0.07\,M_\odot$)~\cite{Fonseca:2021wxt}, establishing a strict lower bound on the maximum mass of a non-rotating NS ($M_{\mathrm{TOV}}$). Gravitational-wave observation of GW170817 placed tight bounds on binary tidal deformability, favoring compact radii ($R_{1.4} \lesssim 13.5\,\mathrm{km}$)~\cite{PhysRevLett.119.161101}. Simultaneously, NICER pulse-profile modeling has constrained pulsar radii across a wide mass spectrum, notably PSR~J0030+0451~\cite{Vinciguerra:2023qxq}, PSR~J0437--4715~\cite{Choudhury:2024xbk}, PSR~J0614--3329~\cite{Mauviard:2025dmd}, and PSR~J1614--2230~\cite{Mauviard:2026gzc}. Non-parametric methods in EOS construction integrate all this information, together with QCD ab-initio calculations at the two extremes, near nuclear saturation density and in the perturbative regime. They provide global thermodynamic constraints on the EOS in (pressure $P$, energy density $\varepsilon$, square of sound speed $c_s^2$) space, and further point out that a hadron--quark transition takes place in massive NSs\cite{Han:2022rug}.

From the perspective of statistical mechanics, an intrinsic first-order phase transition does not originate from two disconnected physical systems, but is described by a single grand partition function in the thermodynamic limit~\cite{Yang:1952be,Lee:1952pf}. In unified field theories based on QCD, competing vacua separated by an energy barrier produce an inflection domain in the effective potential, generating spinodal instability where $dP/dn < 0$ ($n$ is the baryon number density) and $c_s^2 < 0$~\cite{Yang:1952be,Lee:1952pf,Lebowitz:1966}. To restore mechanical stability in macroscopic thermodynamic equilibrium, a Maxwell construction is applied, establishing a constant-pressure phase coexistence plateau with $c_s^2 = 0$.  Conversely, standard hadron--quark hybrid constructions typically Maxwell-match two separately stable and disconnected models, artificially imposing a phase boundary where the underlying microphysics contains no spinodal mechanism. Whether a realistic hadron--quark unified EOS deviates from the effective models is a valuable question, which is strongly connected with the mechanism of hadron--quark transition.

In this article, we synthesize our recent developments from multi-messenger astronomy, non-parametric reconstructions, and numerical simulations addressing this question. Section~\ref{sec:cs2_framework} details the physical origin of the sound-speed structure, the action-optimized non-parametric bridge, and the governing influence of $M_{\mathrm{TOV}}$. Section~\ref{sec:huang_gao} presents the microscopic realization and Bayesian model comparison of hadron--quark transition mechanisms. Section~\ref{sec:mergers} demonstrates how post-merger kilohertz gravitational waves resolve static degeneracies. Section~\ref{sec:outlook} presents the summary and outlook. Throughout this article, we adopt natural units ($\hbar=c=1$).

\section{The Sound-Speed Structure and Non-Parametric Methodology}
\label{sec:cs2_framework}

\subsection{Origin of the Sound-Speed Peak and High-Density Softening}
\label{subsec:cs2_origin}

The dense matter EOS represents a coupled two-point boundary-value problem bridging disparate physical regimes. At low densities, chiral effective field theory ($\chi$EFT) provides reliable microscopic calculations up to near the nuclear saturation density ($n \lesssim n_{\mathrm{sat}}$)~\cite{Drischler:2020hwi}. At ultra-high densities ($\mu_B = 2.6\,\mathrm{GeV}$, $n \sim 40\,n_{\mathrm{sat}}$), perturbative QCD (pQCD) governed by asymptotic freedom establishes an exact conformal boundary condition $(P_{\mathrm{pQCD}}, \varepsilon_{\mathrm{pQCD}})$ with $c_s^2 \to 1/3$~\cite{Kurkela:2009gj,Gorda:2022jvk}, where the condition of causality and thermodynamic stability is easily considered in $c_s^2$ space with $0 \le c_s^2 \le 1$. Confronting multi-messenger observations with these boundary conditions, model-agnostic Bayesian inferences~\cite{Han:2022rug,Huang:2026jgl} consistently show that the EOS stiffens above $\chi$EFT predictions at $1\text{--}2\,n_{\mathrm{sat}}$, forming a prominent peak in the squared sound speed $c_s^2(n) \equiv dP/d\varepsilon$ followed by pronounced softening in the cores of the heaviest NSs.

\begin{figure}[t]
\centering
\includegraphics[width=0.72\columnwidth]{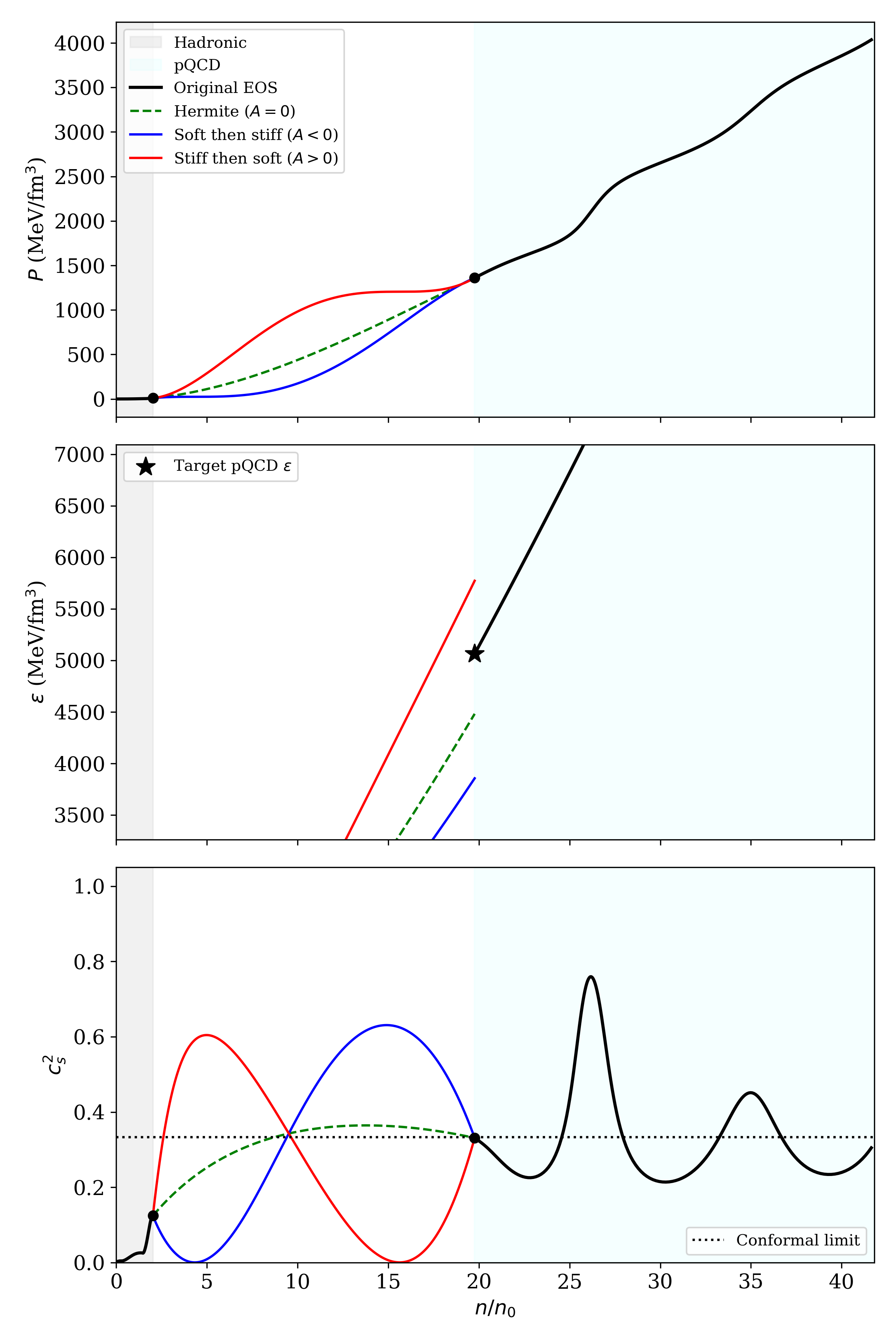}
\caption{Thermodynamic boundary mechanics dictating the non-monotonic sound-speed structure~\cite{Huang:2026jgl}. Varying the shape parameter $A$ connects low-density $\chi$EFT to asymptotic pQCD through $A=0$ (monotonic baseline, green dashed), $A<0$ (initially soft, blue solid), and $A>0$ (early stiffening followed by softening required by $\partial_n \varepsilon = (\varepsilon+P)/n$, red solid).}
\label{fig:cs2_origin}
\end{figure}

As shown in the interpolation framework of Huang et al.~\cite{Huang:2026jgl}, matching both $P$ and $\varepsilon$ at the pQCD endpoint tightly constrains the sound-speed trajectory because $\varepsilon(n)$ accumulates the pressure integral via $d\varepsilon/dn = (\varepsilon + P)/n$. Supporting $\sim 2\,M_\odot$ pulsars~\cite{Fonseca:2021wxt} while satisfying the compact radii favored by GW170817 ($\tilde{\Lambda}_{1.4} \le 580$)~\cite{PhysRevLett.119.161101} and NICER requires the EOS to remain soft around $n_{\mathrm{sat}}$ but stiffen rapidly at $2\text{--}4\,n_{\mathrm{sat}}$ to $c_{s,\mathrm{peak}}^2 \approx 0.6\text{--}0.7$ ~\cite{Han:2022rug}. In a simplified cubic Hermite basis $P(n) = P_{\mathrm{Hermite}}(n) + A x^2(1-x)^2$ (where $x = (n-n_1)/(n_2-n_1)$ is the normalized density and $n_1, n_2$ are the boundary densities) preserving the endpoints (Fig.~\ref{fig:cs2_origin}), $A=0$ gives a monotonic baseline and $A<0$ is a soft-then-stiff form, whereas observationally favored trajectories ($A>0$) exhibit early stiffening that accelerates $\varepsilon(n)$ accumulation, resulting in the highest $\varepsilon$ at the high-density endpoint. Therefore, thermodynamics requires stronger softening to reach the pQCD target in the case of early stiffening.

\subsection{The Action-Optimized Non-Parametric Bridge}
\label{subsec:action_framework}

Non-parametric inference bridges the low-density $\chi$EFT regime and the high-density pQCD limit without imposing rigid functional forms. In Ref.~\cite{Huang:2026jgl}, we showed that because finding a trajectory between known endpoints is a variational problem, the statistical EOS from the nuclear crust to the pQCD regime can be constructed straightforwardly in $c_s^2(n)$ space using a thermodynamic action that preserves continuity in $(P, \varepsilon)$. Since endpoint mismatch arises from an asymmetric deviation between $P$ and $\varepsilon$, we define the transverse residual $R(n)$ relative to the causal pQCD target state,
\begin{equation}
R(n) \approx \frac{(P(n) - P_{\mathrm{tar}}) - c_{s,\mathrm{tar}}^2 (\varepsilon(n) - \varepsilon_{\mathrm{tar}})}{P_{\mathrm{high}}},
\end{equation}
where $R(n) \gg 0$ implies mechanical instability ($c_{s,\mathrm{rem}}^2 < 0$) and $R(n) \ll 0$ violates causality ($c_{s,\mathrm{rem}}^2 > 1$), making $c_{s,\mathrm{tar}}^2$ the unique reference ensuring causal and stable reachability. We then formulate the arc-length action functional between the low-density ($n_{\mathrm{low}}$) and high-density ($n_{\mathrm{high}}$) boundaries,
\begin{equation}
S = \int_{n_{\mathrm{low}}}^{n_{\mathrm{high}}} \sqrt{\dot{R}^2(n) + \Omega^2 R^2(n)} \, dn, \quad \Omega = \frac{2\pi}{n_{\mathrm{high}} - n_{\mathrm{low}}}.
\end{equation}
Minimizing $S$ variationally balances local variation $\dot{R}$ against cumulative drift $R$, connecting the $\chi$EFT crust to N$^3$LO pQCD and bounding the endpoint residual via
\begin{equation}
R(n_{\mathrm{high}})\big|_{\delta S=0}
= \int_{n_{\mathrm{low}}}^{n_{\mathrm{high}}} \dot{R}(n) \, dn \,\big|_{\delta S=0}
\le S_{\min}.
\label{eq:RS}
\end{equation}

\subsection{Influence of \texorpdfstring{$M_{\mathrm{TOV}}$}{M\_TOV} on the Sound-Speed Profile}
\label{subsec:mtov_impact}

The maximum gravitational mass of non-rotating NSs, $M_{\mathrm{TOV}}$, governs the morphology of $c_s^2(n)$. Using the non-parametric crust-to-pQCD prior~\cite{Huang:2026jgl}, multi-messenger constraints yield a non-monotonic posterior with $c_{s,\mathrm{peak}}^2 = 0.67^{+0.12}_{-0.12}$, followed by extended softening below $c_s^2 = 1/3$ before returning toward $1/3$ near $\sim 30\,n_{\mathrm{sat}}$. The inferred maximum mass is moderate, $M_{\mathrm{TOV}} = 2.11^{+0.11}_{-0.09}\,M_\odot$ (95\% upper limit $2.35\,M_\odot$), with compact radii $R_{\mathrm{TOV}} = 10.85^{+0.54}_{-0.43}\,\mathrm{km}$ consistent with recent NICER measurements of PSR~J1614--2230~\cite{Mauviard:2026gzc}. This $c_s^2$ profile realizes the thermodynamic structure of a generalized quark--hadron crossover~\cite{Masuda:2012ed}.

\begin{figure}[t]
\centering
\includegraphics[width=0.75\columnwidth]{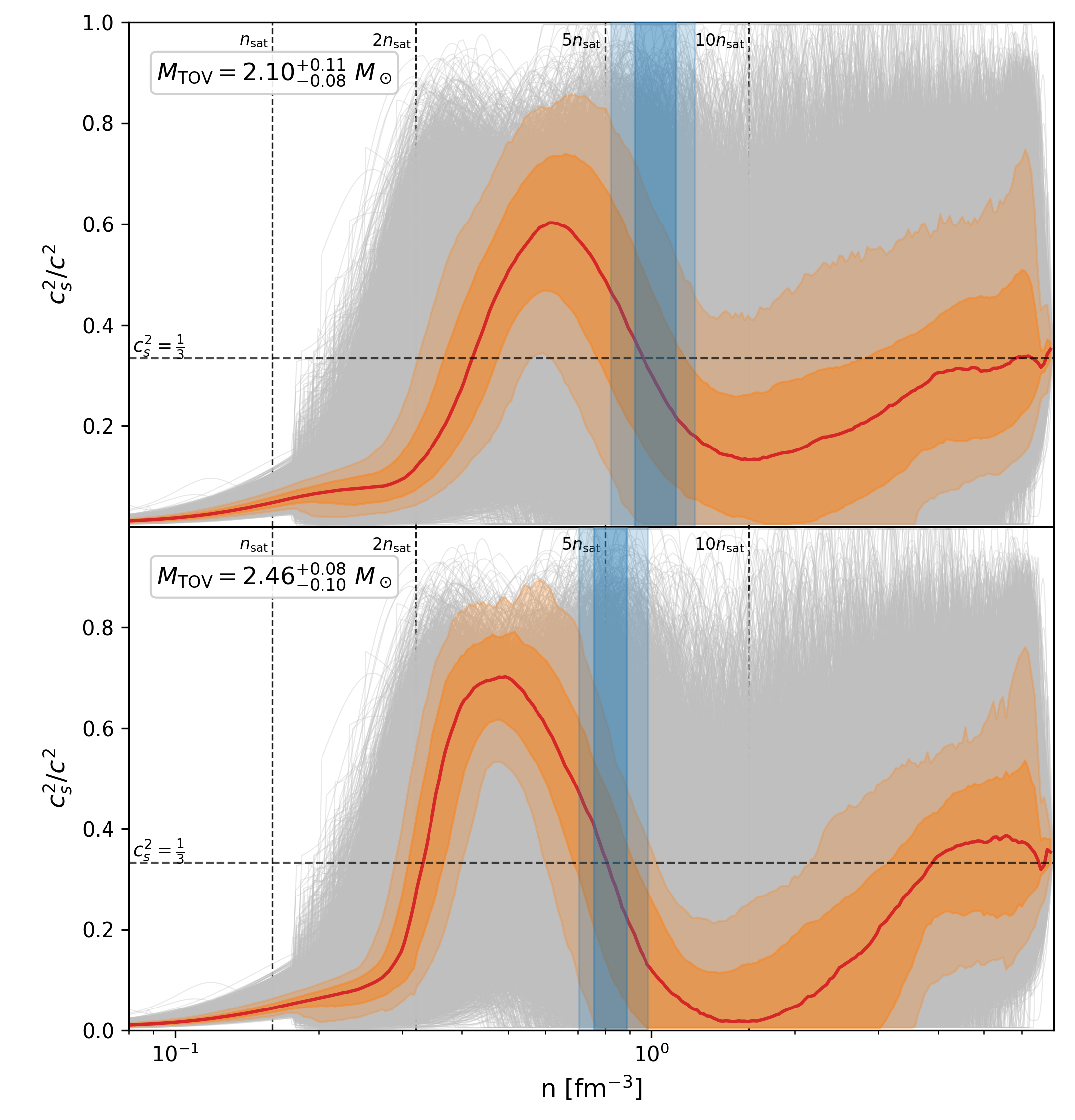}
\caption{Influence of $M_{\mathrm{TOV}}$ on the squared sound speed $c_s^2(n)$~\cite{Huang:2026jgl}. (a)~Posterior under current multimessenger constraints ($M_{\mathrm{TOV}} \approx 2.11\,M_\odot$). (b)~Posterior assuming a hypothetical pulsar with $M \ge 2.5\,M_\odot$, which amplifies early stiffening and enforces sharp post-peak softening. The blue vertical bands represent the 68\% (dark) and 95\% (light) credible intervals of $n_{\mathrm{TOV}}$.}
\label{fig:cs2_mtov}
\end{figure}

If $M_{\mathrm{TOV}}$ is required to be higher (for instance, if a NS with $M \approx 2.5\,M_\odot$ is observed), the required intermediate stiffening must be substantially amplified (Fig.~\ref{fig:cs2_mtov}). This forces $c_{s,\mathrm{peak}}^2$ closer to the causal limit ($c_s^2 \to 1$) and shifts the peak onset to lower densities. In this case, the EOS after the $c_s^2$ peak would be very soft, which enforces a strong QCD phase boundary.

However, inferring $M_{\mathrm{TOV}}$ from astronomical observations is indirect. Radio pulsar timing (e.g., PSR~J0740+6620 at $2.08 \pm 0.07\,M_\odot$~\cite{Fonseca:2021wxt}) provides a strict lower bound rather than the collapse threshold. In addition, the theoretical $M_{\mathrm{TOV}}$ computed from the TOV equations may not be realized if stellar formation channels fail to produce remnants near the stability boundary.

\section{Testing Microscopic Hadron--Quark Models against the Statistical EOSs}
\label{sec:huang_gao}

From a statistical-mechanics perspective, a first-order phase transition is governed by a single grand partition function in the thermodynamic limit~\cite{Yang:1952be,Lee:1952pf}. An intrinsic first-order transition is marked by mechanical instability of homogeneous matter against density fluctuations, defining the spinodal region where $dP/dn < 0$ and $c_s^2 < 0$. In equilibrium, phase separation restores convexity by replacing the unstable branch with the flat Maxwell plateau ($c_s^2 = 0$)~\cite{Lebowitz:1966}. A first-order boundary is therefore the equilibrium manifestation of an underlying spinodal instability. This exposes the limitation of standard hybrid constructions in NS EOS, which Maxwell-match two separately stable, disconnected models ($c_s^2 > 0$) without a dynamical instability. Conversely, if a unified trajectory remains mechanically stable ($c_s^2 > 0$) throughout, phase boundary may not be required and the transition would be an intrinsic crossover.

Empirically testing whether dense matter in neutron-star cores deviates from isolated effective descriptions requires confronting candidate microscopic models directly with multi-messenger constraints. In Ref.~\cite{Huang:2026rkc}, we adopted an alternative strategy by treating the multi-messenger constrained, non-parametric statistical EOS as an empirical data benchmark in the correlated $(P, c_s^2)$ plane. Because this data-driven benchmark synthesizes low-density chiral effective field theory, asymptotic perturbative QCD, and astrophysical observations in a model-agnostic manner, it provides a direct thermodynamic target for testing specific, physically motivated microscopic theories.

In the hadronic sector, we employ the Parity Doublet Model~\cite{Motohiro:2015taa}, treating the nucleon $N(939)$ and its negative-parity partner $N(1535)$ as chiral partners that become degenerate at a finite chiral-invariant mass $M_0$ when the chiral condensate vanishes, as supported by lattice QCD~\cite{Aarts:2017rrl} and QCD sum rules~\cite{Lee:2023ofg}. For deconfined quark matter, we adopt the three-flavor Nambu--Jona-Lasinio model~\cite{Baym:2017whm} incorporating dynamical chiral symmetry restoration, vector repulsion, and color--flavor-locked (CFL) diquark pairing. Because both models are tightly constrained by QCD symmetries with few free parameters, confronting them with the statistical EOS stringently tests competing transition mechanisms.

\begin{figure*}[t]
\centering
\includegraphics[width=0.68\textwidth]{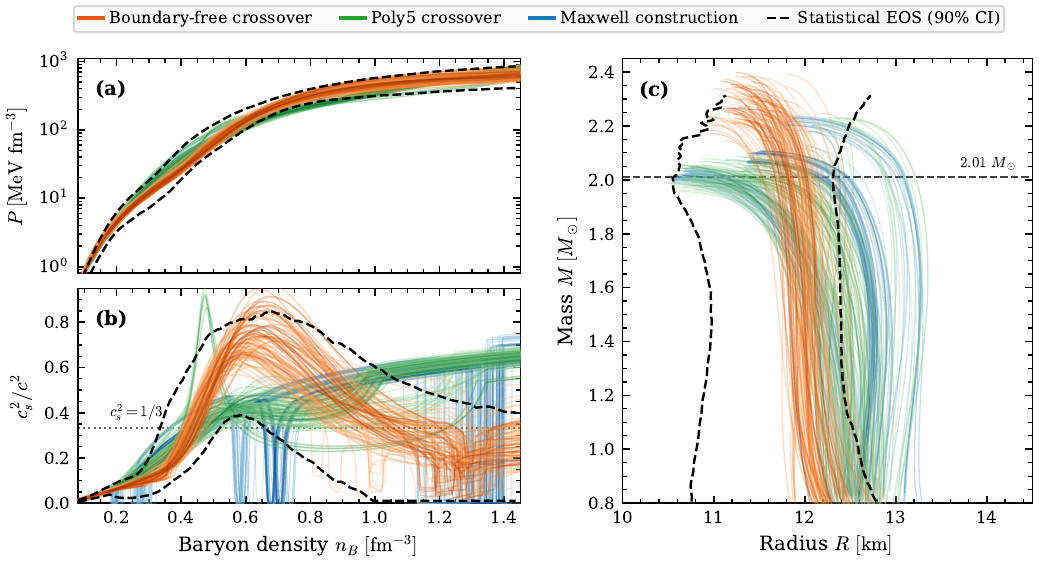}
\caption{Microscopic realization and Bayesian confrontation against the non-parametric statistical EOS benchmark~\cite{Huang:2026rkc}. (a)~Pressure $P$ and (b)~squared sound speed $c_s^2/c^2$ versus baryon density $n_B$, comparing the continuous crossover and two-phase Maxwell construction. (c)~Mass--radius ($M\text{--}R$) relations confronted with NICER, radio-timing, and gravitational-wave constraints.}
\label{fig:eos_mr}
\end{figure*}

We systematically compared three transition mechanisms, including a boundary-free smooth crossover based on energy-density interpolation\cite{Masuda:2012ed}, a fifth-order polynomial crossover with fixed boundaries\cite{Baym:2019iky,Kojo:2021wax}, and a conventional two-phase Maxwell construction. Bayesian model comparison reveals that the boundary-free crossover is overwhelmingly favored over the Maxwell construction by $\Delta\ln\mathcal{Z} = +7.20 \pm 0.28$, and over the polynomial interpolation by $\Delta\ln\mathcal{Z} = +5.16 \pm 0.26$, as illustrated in Fig.~\ref{fig:eos_mr}.

Crucially, the inferred parameters of the favored crossover align well with microphysical expectations. The chiral-invariant mass $M_0 = 834^{+28}_{-92}\,\mathrm{MeV}$ indicates that most of the nucleon mass originates outside spontaneous chiral symmetry breaking, delaying the $N(1535)$ onset beyond the crossover region and preventing hadronic softening. In the quark sector, the inferred CFL pairing gap $\Delta_{\mathrm{CFL}} = 88^{+28}_{-22}\,\mathrm{MeV}$ agrees well with theoretical expectations of $10\text{--}100\,\mathrm{MeV}$~\cite{Alford:2007xm,Tang:2026pqc}. In contrast, the Maxwell construction requires an exceedingly large pairing gap ($\Delta_{\mathrm{CFL}} > 200\,\mathrm{MeV}$) to force a two-phase pressure intersection.

\section{Prospects for Kilohertz Gravitational Waves}
\label{sec:mergers}

\begin{figure*}[t]
\centering
\includegraphics[width=0.80\textwidth]{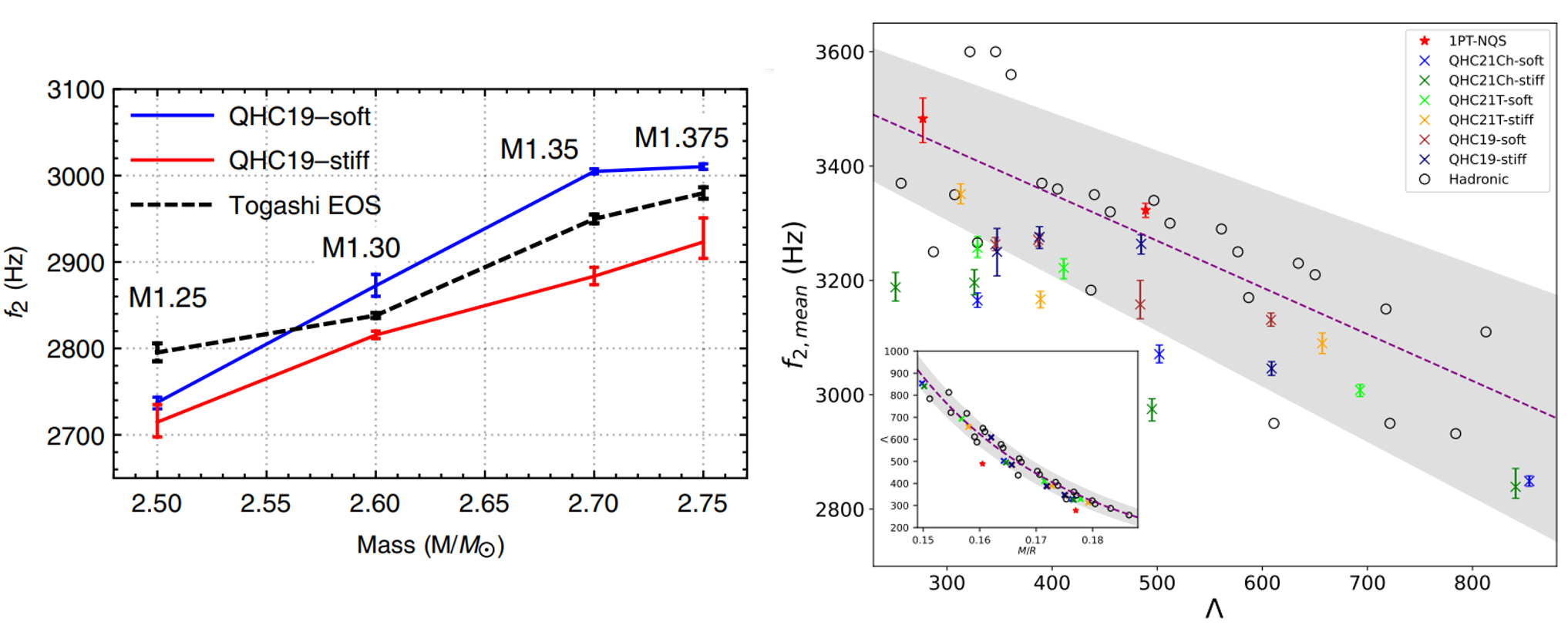}
\caption{(a)~Post-merger peak frequency $f_2$ versus total binary mass for the QHC19 crossover EOSs (soft and stiff) and the hadronic Togashi EOS; crossover stiffening lowers $f_2$ for the stiff EOS at all masses and for the soft one at low masses~\cite{Huang:2022mqp}. (b)~$f_{2,\mathrm{mean}}$ versus tidal deformability $\Lambda$ for hadronic (open circles), crossover (crosses), and first-order neutron--quark star (stars) EOSs; the shaded band is the hadronic quasi-universal relation, and the inset shows the compactness dependence~\cite{Hensh:2024onv}.}

\label{fig:f2_combined}
\end{figure*}

Static astronomical observations of equilibrium NSs have limited sensitivity to the inner core. As discussed in Sec.~\ref{subsec:mtov_impact}, although $M_{\mathrm{TOV}}$ strongly shapes the supranuclear sound-speed peak and subsequent softening, it cannot be directly measured. Consequently, distinct core $c_s^2$ profiles can produce nearly identical $M\text{--}R$ curves. In particular, when the quark degree of freedom already exist in lightest NS, it leads to the neutron--quark star degeneracy~\cite{Hensh:2024onv}. Binary neutron star mergers overcome these static degeneracies by providing richer dynamical observables and probing additional finite-temperature EOS features~\cite{Baiotti:2016qnr}. In general-relativistic hydrodynamic (GRHD) simulations, post-merger oscillations excite kilohertz gravitational-wave peaks ($f_1, f_2, f_3$), where the dominant rotation-driven bar-mode $f_2$ directly tracks rotation rate of the remnant core~\cite{Hanauske:2016gia}.

In Huang et al.~\cite{Huang:2022mqp}, we performed GRHD simulations comparing quark--hadron crossover models (QHC19) against the purely hadronic Togashi EOS baseline~\cite{Togashi:2017mjp}. For canonical low-mass stars ($M \sim 1.4\,M_\odot$), QHC19 shares nearly identical radii ($R_{1.4} \approx 11.6\,\mathrm{km}$) and tidal deformabilities ($\Lambda_{1.4} \approx 390$) with Togashi EOS, making their inspiral signals indistinguishable. However, intermediate-density crossover stiffening at $2\text{--}4\,n_{\mathrm{sat}}$ supports higher maximum masses ($M_{\mathrm{TOV}} \approx 2.06\text{--}2.24\,M_\odot$) whose dynamical effects emerge after merger. For QHC19-stiff (the QHC19 model with high-$c_s^2$ peak), intermediate stiffening enlarges the remnant and reduces its rotation rate, shifting $f_2$ downward by $\Delta f_2 \equiv f_2^{\mathrm{crossover}} - f_2^{\mathrm{baseline}} \simeq -(50\text{--}100)\,\mathrm{Hz}$ across all binary masses (Fig.~\ref{fig:f2_combined}a). For QHC19-soft (the QHC19 model with low-$c_s^2$ peak), massive binaries compress the core into the softer high-density branch ($n \gtrsim 4\,n_{\mathrm{sat}}$), causing the remnant to contract and $f_2$ to rise above the hadronic baseline, so $\Delta f_2 < 0$ persists only in lower-mass binaries. This downward shift contrasts sharply with strong first-order phase transitions, where softening compactifies the core and drives $f_2$ upward ($\Delta f_2 > 0$).

To test whether quark-matter signatures can be distinguished systematically, Hensh et al.~\cite{Hensh:2024onv} examined quasi-universal relations between $f_2$ and the tidal deformability $\Lambda$ across hadronic, crossover, and first-order models (Fig.~\ref{fig:f2_combined}b), uncovering a selection effect governed by the remnant survival lifetime. As binary mass increases in QHC models, remnants probing the stiff intermediate-density branch survive as hypermassive NSs with a distinct kilohertz $f_2$ peak. Once the binary mass is large enough for the softer high-density branch to dominate, however, the remnant collapses to a black hole within $\sim 2\,\mathrm{ms}$. Such short-lived remnants fall above the no-$f_2$ threshold (about $0.3\,M_\odot$ in total binary mass below the prompt-collapse threshold for QHC21Ch-stiff~\cite{Hensh:2024onv}). Consequently, surviving remnants with an observable $f_2$ selectively sample only the stiff intermediate branch of the QHC EOS while the soft high-density branch is masked by collapse, placing all QHC models systematically below the hadronic quasi-universal band in the $f_{2,\mathrm{mean}}$--$\Lambda$ plane (Fig.~\ref{fig:f2_combined}b).

\begin{figure*}[t]
\centering
\includegraphics[width=0.75\textwidth]{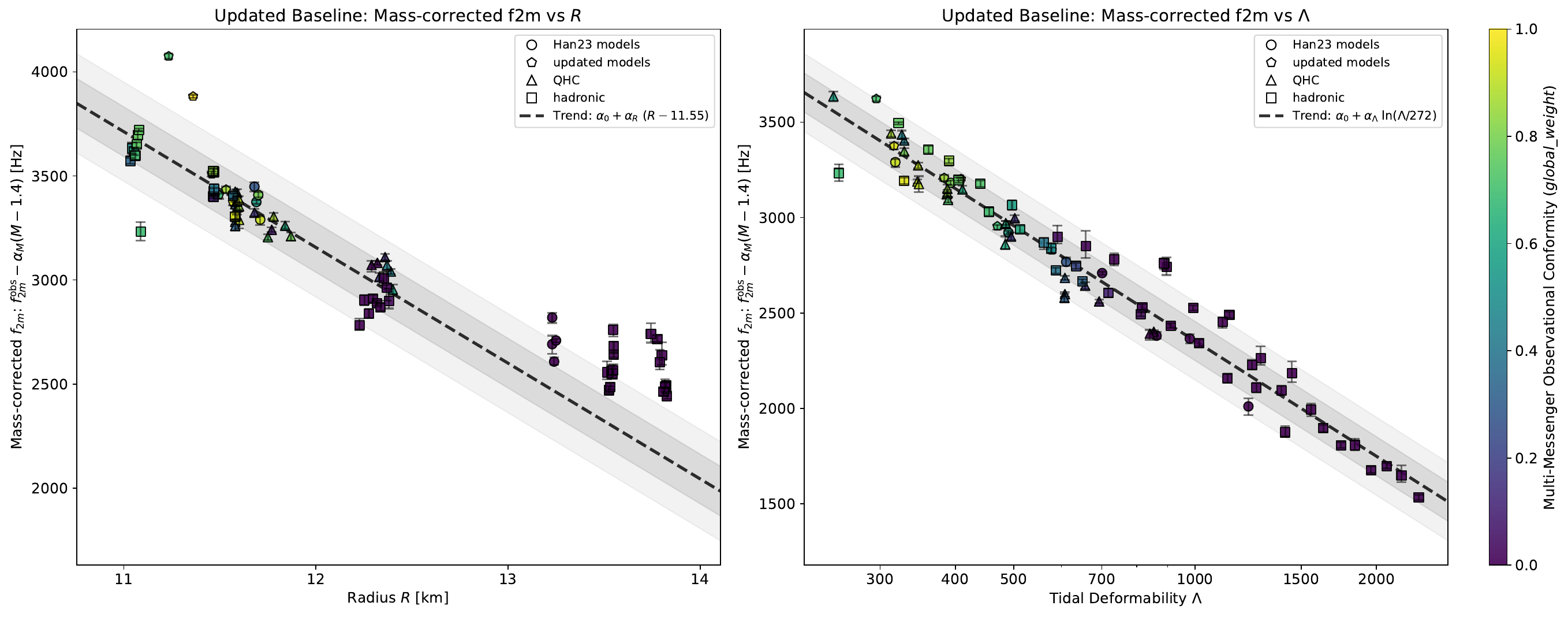}
\caption{Mass-corrected post-merger frequency $\delta f_2 \equiv f_{2,\mathrm{mean}} - \alpha_M(M - 1.4\,M_\odot)$ versus radius $R$ (left) and tidal deformability $\Lambda$ (right) for the 82-EOS sample, derived from the fits $f_2^{\mathrm{fit}} = \alpha_0 + \alpha_M(M - 1.4\,M_\odot) + \alpha_X g(X)$ with $g(R) = R - 11.55\,\mathrm{km}$ and $g(\Lambda) = \ln(\Lambda/272)$. The best-fit parameters are $(\alpha_0, \alpha_M, \alpha_R) = (3406.7\,\mathrm{Hz},\, +1555.3\,\mathrm{Hz}\,M_\odot^{-1},\, -556.2\,\mathrm{Hz}\,\mathrm{km}^{-1})$ and $(\alpha_0, \alpha_M, \alpha_\Lambda) = (3487.4\,\mathrm{Hz},\, -2982.0\,\mathrm{Hz}\,M_\odot^{-1},\, -871.0\,\mathrm{Hz})$.}
\label{fig:cqg_scatter}
\end{figure*}

Building on these results, Huang and Baiotti~\cite{Huang:2026txu} extended GRHD simulations to 82 EOSs constrained by multi-messenger observations, compressing the post-merger $f_2$ spread from $>500\,\mathrm{Hz}$ in unconstrained priors to $\sim 100\,\mathrm{Hz}$. We introduced the mass-corrected frequency $\delta f_2 \equiv f_{2,\mathrm{mean}} - \alpha_M (M - 1.4\,M_\odot)$, which follows tight linear and logarithmic trends with stellar radius $R$ and tidal deformability $\Lambda$ (Fig.~\ref{fig:cqg_scatter}), and verified the multi-peak relation $(f_1 + f_3)/2 \approx f_{2,\mathrm{mean}}$ within $\sim 116\,\mathrm{Hz}$. These calibrated quasi-universal relations provide sharp targets for third-generation gravitational-wave observatories in the 2030s and offer a dynamical probe of the finite-temperature QCD phase diagram at high baryon chemical potentials.

\section{Summary and Outlook}
\label{sec:outlook}
This paper synthesizes a framework bridging multimessenger astronomy, numerical relativity, and nuclear theory. Non-parametric Bayesian inference maps astrophysical and nuclear constraints into a correlated $(P, c_s^2)$ benchmark that decisively favors a continuous crossover over two-phase Maxwell matching. While static observations remain bounded by core insensitivity and sound-speed degeneracies, binary neutron star mergers break these degeneracies through the post-merger GW. In the 2030s, third-generation gravitational-wave observatories (e.g., Einstein Telescope\cite{Punturo2010} and Cosmic Explorer\cite{Reitze2019}) will routinely resolve these kilohertz post-merger dynamics, mapping the QCD phase diagram across the $(T, \mu_B)$ plane. 

\smallskip
\noindent{\footnotesize\textbf{Declaration of competing interest.} The author declares no competing financial interests or personal relationships.\par}
\smallskip
\noindent{\footnotesize\textbf{Acknowledgements.} The author thanks collaborators whose works are synthesised here, and the organisers of QCS~2026. Computations were performed on the Hokusai Bigwaterfall supercomputer at RIKEN. Y.-J.H.\ is supported by NSFC (Grants No.~12588101, No.~12233011, No.~12303056), the CAS Project for Young Scientists in Basic Research (No.~YSBR-088), and the China Postdoctoral Science Foundation (No.~GZC20241915).\par}

\let\oldbibliography\thebibliography
\renewcommand{\thebibliography}[1]{%
  \oldbibliography{#1}%
  \scriptsize
  \setlength{\itemsep}{0pt}%
  \setlength{\parsep}{0pt}%
}
\bibliographystyle{elsarticle-num}
\bibliography{refs}

@article{Yang:1952be,
    author = "Yang, C. N. and Lee, T. D.",
    title = "{Statistical Theory of Equations of State and Phase Transitions. I. Theory of Condensation}",
    doi = "10.1103/PhysRev.87.404",
    journal = "Phys. Rev.",
    volume = "87",
    pages = "404--410",
    year = "1952"
}

@article{Lee:1952pf,
    author = "Lee, T. D. and Yang, C. N.",
    title = "{Statistical Theory of Equations of State and Phase Transitions. II. Lattice Gas and Ising Model}",
    doi = "10.1103/PhysRev.87.410",
    journal = "Phys. Rev.",
    volume = "87",
    pages = "410--419",
    year = "1952"
}

@article{Lebowitz:1966,
    author = "Lebowitz, J. L. and Penrose, O.",
    title = "{Rigorous Treatment of the Van Der Waals-Maxwell Theory of the Liquid-Vapor Transition}",
    doi = "10.1063/1.1704821",
    journal = "J. Math. Phys.",
    volume = "7",
    pages = "98--113",
    year = "1966"
}

@article{Baym:2017whm,
    author = "Baym, Gordon and Hatsuda, Tetsuo and Kojo, Toru and Powell, Philip D. and Song, Yifan and Takatsuka, Tatsuyuki",
    title = "{From hadrons to quarks in neutron stars: a review}",
    eprint = "1707.04966",
    archivePrefix = "arXiv",
    primaryClass = "astro-ph.HE",
    reportNumber = "RIKEN-ITHEMS-REPORT-17, RIKEN-QHP-316, RIKEN-iTHEMS-Report-17",
    doi = "10.1088/1361-6633/aaae14",
    journal = "Rept. Prog. Phys.",
    volume = "81",
    number = "5",
    pages = "056902",
    year = "2018"
}

@article{Aarts:2017rrl,
    author = {Aarts, Gert and Allton, Chris and De Boni, Davide and Hands, Simon and J\"ager, Benjamin and Praki, Chrisanthi and Skullerud, Jon-Ivar},
    title = "{Light baryons below and above the deconfinement transition: medium effects and parity doubling}",
    eprint = "1703.09246",
    archivePrefix = "arXiv",
    primaryClass = "hep-lat",
    doi = "10.1007/JHEP06(2017)034",
    journal = "JHEP",
    volume = "06",
    pages = "034",
    year = "2017"
}

@article{Motohiro:2015taa,
    author = "Motohiro, Yuichi and Kim, Youngman and Harada, Masayasu",
    title = "{Asymmetric nuclear matter in a parity doublet model with hidden local symmetry}",
    eprint = "1505.00988",
    archivePrefix = "arXiv",
    primaryClass = "nucl-th",
    doi = "10.1103/PhysRevC.92.025201",
    journal = "Phys. Rev. C",
    volume = "92",
    number = "2",
    pages = "025201",
    year = "2015",
    note = "[Erratum: Phys.Rev.C 95, 059903 (2017)]"
}

@article{PhysRevLett.119.161101,
  title = {GW170817: Observation of Gravitational Waves from a Binary Neutron Star Inspiral},
  author = {Abbott, B. P. and others},
  collaboration = {LIGO Scientific Collaboration and Virgo Collaboration},
  journal = {Phys. Rev. Lett.},
  volume = {119},
  issue = {16},
  pages = {161101},
  numpages = {18},
  year = {2017},
  month = {Oct},
  publisher = {American Physical Society},
  doi = {10.1103/PhysRevLett.119.161101},
  url = {https://link.aps.org/doi/10.1103/PhysRevLett.119.161101}
}

@article{Baym:2019iky,
    author = "Baym, Gordon and Furusawa, Shun and Hatsuda, Tetsuo and Kojo, Toru and Togashi, Hajime",
    title = "{New Neutron Star Equation of State with Quark-Hadron Crossover}",
    eprint = "1903.08963",
    archivePrefix = "arXiv",
    primaryClass = "astro-ph.HE",
    reportNumber = "RIKEN-iTHEMS-Report-19",
    doi = "10.3847/1538-4357/ab441e",
    journal = "Astrophys. J.",
    volume = "885",
    pages = "42",
    year = "2019"
}

@article{Masuda:2012ed,
    author = "Masuda, Kota and Hatsuda, Tetsuo and Takatsuka, Tatsuyuki",
    title = "{Hadron\textendash{}quark crossover and massive hybrid stars}",
    eprint = "1212.6803",
    archivePrefix = "arXiv",
    primaryClass = "nucl-th",
    doi = "10.1093/ptep/ptt045",
    journal = "PTEP",
    volume = "2013",
    number = "7",
    pages = "073D01",
    year = "2013"
}

@article{Togashi:2017mjp,
    author = "Togashi, H. and Nakazato, K. and Takehara, Y. and Yamamuro, S. and Suzuki, H. and Takano, M.",
    title = "{Nuclear equation of state for core-collapse supernova simulations with realistic nuclear forces}",
    eprint = "1702.05324",
    archivePrefix = "arXiv",
    primaryClass = "nucl-th",
    doi = "10.1016/j.nuclphysa.2017.02.010",
    journal = "Nucl. Phys. A",
    volume = "961",
    pages = "78--105",
    year = "2017"
}

@article{Drischler:2020hwi,
    author = "Drischler, C. and Furnstahl, R. J. and Melendez, J. A. and Phillips, D. R.",
    title = "{How Well Do We Know the Neutron-Matter Equation of State at the Densities Inside Neutron Stars? A Bayesian Approach with Correlated Uncertainties}",
    eprint = "2004.07232",
    archivePrefix = "arXiv",
    primaryClass = "nucl-th",
    doi = "10.1103/PhysRevLett.125.202702",
    journal = "Phys. Rev. Lett.",
    volume = "125",
    number = "20",
    pages = "202702",
    year = "2020"
}

@article{Huang:2022mqp,
    author = "Huang, Yong-Jia and Baiotti, Luca and Kojo, Toru and Takami, Kentaro and Sotani, Hajime and Togashi, Hajime and Hatsuda, Tetsuo and Nagataki, Shigehiro and Fan, Yi-Zhong",
    title = "{Merger and Postmerger of Binary Neutron Stars with a Quark-Hadron Crossover Equation of State}",
    eprint = "2203.04528",
    archivePrefix = "arXiv",
    primaryClass = "astro-ph.HE",
    reportNumber = "RIKEN-iTHEMS-Report-22",
    doi = "10.1103/PhysRevLett.129.181101",
    journal = "Phys. Rev. Lett.",
    volume = "129",
    number = "18",
    pages = "181101",
    year = "2022"
}

@article{Huang:2026rkc,
    author = "Huang, Yong-Jia and Gao, Bikai",
    title = "{Evidence for a Continuous Hadron--Quark Transition in Cold Dense Matter}",
    eprint = "2609.22450",
    archivePrefix = "arXiv",
    primaryClass = "nucl-th",
    reportNumber = "RIKEN-iTHEMS-Report-26",
    month = "9",
    year = "2026"
}

@article{Kojo:2021wax,
    author = "Kojo, Toru and Baym, Gordon and Hatsuda, Tetsuo",
    title = "{Implications of NICER for Neutron Star Matter: The QHC21 Equation of State}",
    eprint = "2111.11919",
    archivePrefix = "arXiv",
    primaryClass = "astro-ph.HE",
    reportNumber = "RIKEN-iTHEMS-Report-21",
    doi = "10.3847/1538-4357/ac7876",
    journal = "Astrophys. J.",
    volume = "934",
    number = "1",
    pages = "46",
    year = "2022"
}

@article{Vinciguerra:2023qxq,
    author = "Vinciguerra, Serena and others",
    title = "{An Updated Mass\textendash{}Radius Analysis of the 2017\textendash{}2018 NICER Data Set of PSR J0030+0451}",
    eprint = "2308.09469",
    archivePrefix = "arXiv",
    primaryClass = "astro-ph.HE",
    doi = "10.3847/1538-4357/acfb83",
    journal = "Astrophys. J.",
    volume = "961",
    number = "1",
    pages = "62",
    year = "2024"
}

@article{Huang:2026jgl,
    author = "Huang, Yong-Jia and Tang, Shao-Peng and Fan, Yi-Zhong",
    title = "{The Non-parametric Equation of State Realizes a Generalized Quark-Hadron Crossover}",
    journal = "arXiv e-prints",
    eprint = "2605.08584",
    archivePrefix = "arXiv",
    primaryClass = "astro-ph.HE",
    reportNumber = "RIKEN-iTHEMS-Report-26",
    month = "5",
    year = "2026"
}

@article{Hensh:2024onv,
    author = "Hensh, Sudipta and Huang, Yong-Jia and Kojo, Toru and Baiotti, Luca and Takami, Kentaro and Nagataki, Shigehiro and Sotani, Hajime",
    title = "{Neutron-quark Stars: Discerning Viable Alternatives for the Higher-density Part of the Equation of State of Compact Stars}",
    eprint = "2407.09446",
    archivePrefix = "arXiv",
    primaryClass = "astro-ph.HE",
    reportNumber = "RIKEN-iTHEMS-Report-25, RIKEN-iTHEMS-Report-24",
    doi = "10.3847/2041-8213/ae0031",
    journal = "Astrophys. J. Lett.",
    volume = "991",
    number = "1",
    pages = "L12",
    year = "2025"
}

@article{Huang:2026txu,
    author = "Huang, Yong-Jia and Baiotti, Luca",
    title = "{Post-merger gravitational-wave uncertainties of binary neutron stars under multi-messenger EOS constraints}",
    eprint = "2606.08522",
    archivePrefix = "arXiv",
    primaryClass = "astro-ph.HE",
    reportNumber = "RIKEN-iTHEMS-Report-26",
    doi = "10.1088/1361-6382/ae92c9",
    journal = "Class. Quant. Grav.",
    volume = "43",
    number = "16",
    pages = "165006",
    year = "2026"
}

@article{Tang:2026pqc,
    author = "Tang, Shao-Peng and Huang, Yong-Jia and Fan, Yi-Zhong",
    title = "{Constraining the Color-Superconducting Pairing Gap with Perturbative QCD and Neutron Star Observations}",
    journal = "arXiv preprint",
    eprint = "2606.03707",
    year = "2026"
}

@article{Fonseca:2021wxt,
    author = "Fonseca, E. and others",
    title = "{Refined Mass and Geometric Measurements of the High-Mass PSR J0740+6620}",
    eprint = "2104.00880",
    archivePrefix = "arXiv",
    primaryClass = "astro-ph.HE",
    doi = "10.3847/2041-8213/ac03b8",
    journal = "Astrophys. J. Lett.",
    volume = "915",
    number = "1",
    pages = "L12",
    year = "2021"
}

@article{Kurkela:2009gj,
    author = "Kurkela, Aleksi and Romatschke, Paul and Vuorinen, Aleksi",
    title = "{Cold Quark Matter}",
    eprint = "0912.1856",
    archivePrefix = "arXiv",
    primaryClass = "hep-ph",
    doi = "10.1103/PhysRevD.81.105021",
    journal = "Phys. Rev. D",
    volume = "81",
    pages = "105021",
    year = "2010"
}

@article{Gorda:2022jvk,
    author = "Gorda, Tyler and Komoltsev, Oleg and Kurkela, Aleksi",
    title = "{Ab-initio QCD status of dense nuclear matter}",
    eprint = "2204.11877",
    archivePrefix = "arXiv",
    primaryClass = "nucl-th",
    doi = "10.3847/1538-4357/acc179",
    journal = "Astrophys. J.",
    volume = "950",
    number = "2",
    pages = "107",
    year = "2023"
}

@article{Alford:2007xm,
    author = "Alford, Mark G. and Schmitt, Andreas and Rajagopal, Krishna and Sch{\"a}fer, Thomas",
    title = "{Color superconductivity in dense quark matter}",
    eprint = "0709.4635",
    archivePrefix = "arXiv",
    primaryClass = "hep-ph",
    doi = "10.1103/RevModPhys.80.1455",
    journal = "Rev. Mod. Phys.",
    volume = "80",
    pages = "1455--1515",
    year = "2008"
}

@article{Lee:2023ofg,
    author = "Lee, Su Houng",
    title = "{Chiral Symmetry Breaking and the Masses of Hadrons: A Review}",
    eprint = "2303.14415",
    archivePrefix = "arXiv",
    primaryClass = "hep-ph",
    doi = "10.3390/sym15040799",
    journal = "Symmetry",
    volume = "15",
    number = "4",
    pages = "799",
    year = "2023"
}

@article{Choudhury:2024xbk,
    author = "Choudhury, Devarshi and others",
    title = "{A NICER View of the Nearest and Brightest Millisecond Pulsar: PSR J0437{\textendash}4715}",
    eprint = "2407.06789",
    archivePrefix = "arXiv",
    primaryClass = "astro-ph.HE",
    doi = "10.3847/2041-8213/ad5a6f",
    journal = "Astrophys. J. Lett.",
    volume = "971",
    number = "1",
    pages = "L20",
    year = "2024"
}

@article{Mauviard:2025dmd,
    author = "Mauviard, Lucien and others",
    title = "{A NICER View of the 1.4 M$_{\odot}$ Edge-on Pulsar PSR J0614-3329}",
    eprint = "2506.14883",
    archivePrefix = "arXiv",
    primaryClass = "astro-ph.HE",
    doi = "10.3847/1538-4357/ae145d",
    journal = "Astrophys. J.",
    volume = "995",
    number = "1",
    pages = "60",
    year = "2025"
}

@article{Han:2022rug,
    author = "Han, Ming-Zhe and Huang, Yong-Jia and Tang, Shao-Peng and Fan, Yi-Zhong",
    title = "{Plausible presence of new state in neutron stars with masses above 0.98MTOV}",
    eprint = "2207.13613",
    archivePrefix = "arXiv",
    primaryClass = "astro-ph.HE",
    reportNumber = "RIKEN-iTHEMS-Report-23",
    doi = "10.1016/j.scib.2023.04.007",
    journal = "Sci. Bull.",
    volume = "68",
    pages = "913--919",
    year = "2023"
}

@misc{Mauviard:2026gzc,
    author = "Mauviard, Lucien and others",
    title = "{A NICER view of PSR J1614$-$2230: a massive and compact millisecond pulsar}",
    eprint = "2609.00172",
    archivePrefix = "arXiv",
    primaryClass = "astro-ph.HE",
    month = "8",
    year = "2026"
}

@article{Punturo2010,
  title = {{The Einstein Telescope: a third-generation gravitational wave observatory}},
  author = {Punturo, M. and others},
  journal = {Class. Quant. Grav.},
  volume = {27},
  year = {2010},
  pages = {194002},
  doi = {10.1088/0264-9381/27/19/194002}
}

@article{Reitze2019,
  title = {{Cosmic Explorer: The US Contribution to Gravitational-Wave Astronomy beyond LIGO}},
  author = {Reitze, D. and others},
  journal = {Bull. Am. Astron. Soc.},
  volume = {51},
  year = {2019},
  pages = {035}
}

@article{Baiotti:2016qnr,
    author = "Baiotti, Luca and Rezzolla, Luciano",
    title = "{Binary neutron star mergers: a review of Einstein{\textquoteright}s richest laboratory}",
    eprint = "1607.03540",
    archivePrefix = "arXiv",
    primaryClass = "gr-qc",
    doi = "10.1088/1361-6633/aa67bb",
    journal = "Rept. Prog. Phys.",
    volume = "80",
    number = "9",
    pages = "096901",
    year = "2017"
}

@article{Hanauske:2016gia,
    author = {Hanauske, Matthias and Takami, Kentaro and Bovard, Luke and Rezzolla, Luciano and Font, Jos{\'e} A. and Galeazzi, Filippo and St{\"o}cker, Horst},
    title = "{Rotational properties of hypermassive neutron stars from binary mergers}",
    eprint = "1611.07152",
    archivePrefix = "arXiv",
    primaryClass = "gr-qc",
    doi = "10.1103/PhysRevD.96.043004",
    journal = "Phys. Rev. D",
    volume = "96",
    number = "4",
    pages = "043004",
    year = "2017"
}

\end{document}